# Substrate Miscut-Induced Reduction of Polytype Diversity and Activation of Near-Band-Edge Emission in Epitaxial Two-Dimensional InSe Films

Piotr Wojnar[1,2] *, Marta Aleszkiewicz[1], Anna Kaleta[1], Jaroslaw Z. Domagala[1], Zuzanna Śnioch[3], Jan Ligenza[1], Bogusława Kurowska[1], Volodymyr Boledzyuk[4], Tomasz Wojciechowski[1,2]

*1 Institute of Physics, Polish Academy of Sciences, Al. Lotników 32/46, PL-02-668, Warsaw, Poland.*

*2 International Research Centre MagTop, Institute of Physics, Polish Academy of Sciences, Al. Lotników 32/46, PL-02-668Warsaw, Poland*

*3 Institute of Experimental Physics, Faculty of Physics, University of Warsaw, ul. Pasteura 5, PL 02-093 Warsaw, Poland*

*4. Institute for Problems of Materials Science, Chernivtsi Branch, National Academy of Sciences of Ukraine 58001, I. Vilde str., 5, Chernivtsi, Ukraine*

KEYWORDS: van der Waals semiconductors, polytypes, chalcogenides, indium selenide, molecular beam epitaxy, excitonic emission

## Abstract

Several crystalline phases of indium selenide belonging to the family of van der Waals semiconductors are considered as promising building blocks for next-generation electronic and photonic devices owing to their outstanding optical and charge-transport properties. This work focuses on the growth of large-area two-dimensional InSe layers by molecular beam epitaxy on conventional (111)B GaAs substrates, with particular emphasis on the impact of substrate miscut on their structural and optical quality. We find that substrate miscut results in the inclination of the InSe van der Waals planes with respect to the sample surface by an angle corresponding approximately to the miscut angle. Furthermore, the InSe surface consists of parallel, aligned steps, indicating a step-flow growth mechanism. At the same time, the number of possible InSe polytypes present in the films is reduced to two: γ-InSe and ε-InSe. As a result, a distinct near-band-edge emission feature emerges in the photoluminescence spectrum of the two dimensional InSe layers. Our results pave the way for the fabrication of more complex heterostructures involving 2D indium selenide as a barrier semiconductor, such as multiple quantum wells and superlattices, for near-infrared photodetection and light emission.

## Introduction

III–VI monochalcogenides belong to the family of layered van der Waals semiconductors, whose crystal structures are characterized by strong in-plane covalent bonds and weak interlayer van der Waals interactions. Interest in these materials is driven by their excellent optical, chemical, and charge-transport properties [1]. Consequently, their potential applications include solar energy conversion [2], broadband photodetection, photocatalysis [3,4], and spintronics [5,6].

A prominent example of a layered III–VI monochalcogenide is γ-InSe, which consists of Se–In–In–Se quadruple layers held together by van der Waals interactions. This semiconductor has a direct band gap that enables strong optical transitions in the near-infrared spectral range, with the band gap being tunable through control of the layer thickness[7–9]. Combined with its excellent photoresponsivity [10,11] and high electron mobility [9],[12], this property makes InSe particularly well suited for the development of light-emitting and light-detecting devices. Furthermore, the potential of InSe for high-performance electronic applications is underscored by the observation of a nearly ideal two-dimensional (2D) electron gas exhibiting multiple quantized states in few-layer InSe [12].

The epitaxial growth of thin 2D semiconductor films offers a route to fabricating these structures over large areas on wafer-scale substrates, enabling subsequent processing using standard lithographic techniques and facilitating the development of functional device prototypes. Several notable studies have recently advanced the controlled epitaxial growth of III–VI van der Waals materials, including thin layers of GaSe [13–15], InSe [16–23], and GaTe [24],[25], as well as GaSe/InSe superlattices [26].

Despite this progress, the optical performance of epitaxial layers is often inferior to that of mechanically exfoliated flakes. This difference may arise, in part, because, unlike mechanically exfoliated flakes, epitaxial layers are necessarily grown on a substrate, which can significantly influence their structural and optical properties. Several factors, including lattice mismatch between the substrate and the epitaxial layer or atomic interdiffusion across the interface, may degrade the crystalline quality and optical properties of the resulting films. The polymorphism of indium selenide presents an additional challenge to the epitaxial growth of high-quality thin layers of this semiconductor [11,17,18,27,28]. Depending on the epitaxial growth technique and conditions, films containing mixtures of different crystalline phases may form. The growth of phase-pure indium selenide, therefore, requires precise control of the growth parameters [20,29].

Several studies have reported the use of molecular beam epitaxy (MBE) to control the formation of different indium selenide crystal phases [16,22,30,31]. Earlier studies focused primarily on bulk-like $\gamma$-$In_2Se_3$ and $\alpha$-$In_2Se_3$ phases [22,30,31], whereas more recent publications have reported ferroelectric properties in MBE-grown $\alpha$-$In_2Se_3$ thin films[16], the presence of a 2D electron gas in a thin $\gamma$-InSe layer [12], and broadband photodetection using thin $\beta$-$In_2Se_3$ layers [17,32]. In our recent work, we demonstrated the epitaxial growth of thin layers of various 2D indium selenide phases, including $\gamma$-$In_2Se_3$, $\beta$-$In_2Se_3$, and layered InSe, as well as the fabrication of well-controlled heterostructures comprising distinct indium selenide phases on conventional GaAs (111)B substrates [28]. Furthermore, a recent study by another research group reported the growth of 2D InSe films on the same type of substrate in which three InSe polytypes, $\beta$-InSe, $\gamma$-InSe, and $\varepsilon$-InSe, coexist within nanoscale domains [27]. These polytypes differ in their stacking sequences and the relative in-plane arrangements of the Se–In–In–Se quadruple layers. This finding highlights the challenges associated with achieving phase-pure InSe films by molecular beam epitaxy (MBE).

In this work, we demonstrate that substrate miscut is a key parameter governing the structural and optical quality of two-dimensional (2D) indium selenide layers grown on GaAs (111)B substrates, promoting step-flow epitaxial growth. We find that $\gamma$-InSe is the predominant crystalline phase and that the van der Waals planes are tilted with respect to the sample surface by an angle corresponding approximately to the substrate miscut. Furthermore, substrate miscut has a profound impact on the optical properties of InSe layers, as manifested by the emergence of a distinct near-band-edge emission.

## Results

Indium selenide thin films are grown by MBE using separate atomic flux sources for In and Se on GaAs (111)B substrates, either miscut by $5^{\circ}$ toward the [2-1-1] direction or nominally on-axis for comparison. The small lattice mismatch between GaAs (111)B (3.997 Å) and $\gamma$-InSe (4.002 Å) is expected to favor the initial stages of epitaxial growth. The growth is performed at a substrate temperature of 450 ºC and an In/Se flux ratio of 0.6, using the conditions established in our previous work [28]. The InSe growth rate depends on the substrate and is approximately 1 nm $min^{-1}$ for growth on the miscut substrate.

The growth process is monitored by reflection high-energy electron diffraction (RHEED), as shown in Figure 1a. The initial deposition of an approximately 10 nm-thick InSe layer results in more pronounced diffraction streaks, indicating an improvement in surface smoothness. Subsequently, the RHEED pattern remains essentially unchanged and retains its streaky character, consistent with sustained 2D epitaxial growth. The substrate miscut is reflected in the inclination of the diffraction streaks by approximately 5º when the electron beam is aligned parallel to the step edges, i.e., along the [0−11] direction (Figure 1a, top panel). This observation indicates that the InSe crystal structure is tilted with respect to the sample surface by approximately the same angle (Figure 1b). Notably, no such inclination of the diffraction streaks is observed during InSe growth on the nominally on-axis substrate (Figure 1a, bottom panel).

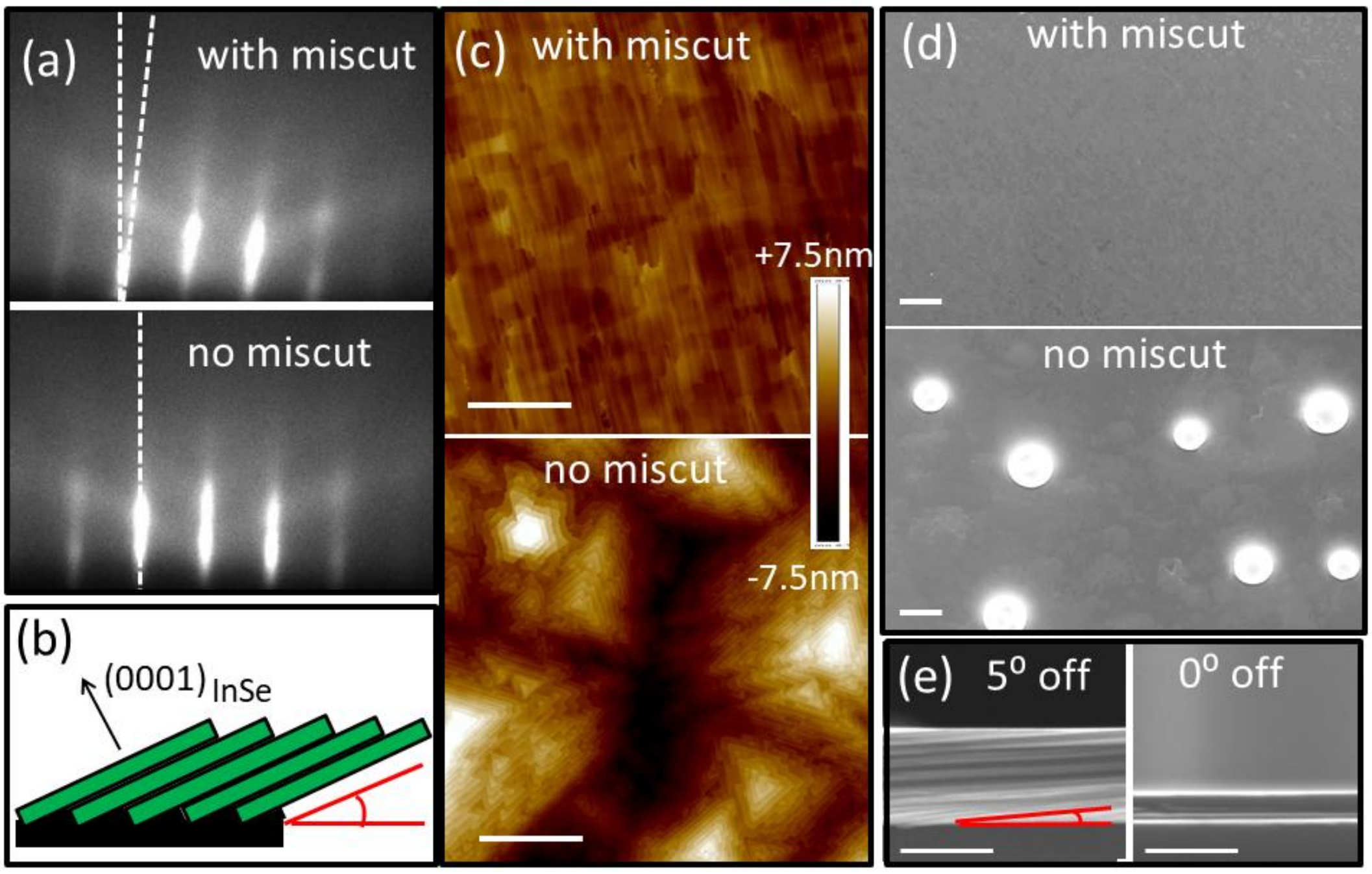

**Figure 1** Growth and characterization of an approximately 200 nm-thick two-dimensional (2D) InSe layer grown by molecular beam epitaxy on GaAs (111)B substrates with a 5° miscut toward [2-1-1] and on a nominally on-axis substrate for comparison**.** (a) Reflection high-energy electron diffraction (RHEED) patterns recorded with the electron beam aligned along the [0-11] direction of the substrate, i.e., parallel to the InSe step edges on the miscut substrate. The inclination of the diffraction streaks indicates that the crystal structure is tilted with respect to the sample surface. (b) Schematic illustration of the orientation of the InSe van der Waals planes relative to the sample surface; the miscut angle is indicated in red. **(c)** Atomic force microscopy (AFM) images showing distinct differences in surface morphologies of the 2D InSe layers grown with and without substrate miscut. Scale bars: 1 μm. **(d)** Scanning electron microscopy (SEM) images showing the formation of indium droplets on the surface of the 2D InSe layer grown on the nominally on-axis substrate. Scale bars: 2 μm. **(e)** Cross-sectional SEM images of the 2D InSe layers showing their thicknesses. Scale bars: 200 nm. The SEM acceleration voltage was 6 kV, and the probe current was 500 pA.

Our results demonstrate that substrate miscut has a significant impact on the growth process and the properties of 2D InSe layers grown by molecular beam epitaxy (MBE). Figure 1c shows representative atomic force microscopy (AFM) images of two InSe layers grown simultaneously by MBE, with the key difference between the samples being the presence or absence of a substrate miscut. For InSe layers grown on the nominally on-axis substrate, the surface is composed of pyramidal features with a broad distribution of lateral sizes, as commonly observed in epitaxially grown III–VI van der Waals semiconductors[17,20,32] (Figure 1c, bottom panel). In contrast, the surface of the InSe layer grown on the miscut substrate exhibits parallelly aligned step edges forming a characteristic step-like morphology (Figure 1c, top panel).

This difference can be explained by the breaking of the threefold symmetry of the GaAs (111) surface due to the substrate miscut. The miscut favors the growth of InSe van der Waals planes with step edges oriented along a single in-plane direction. When the terrace width is smaller than the diffusion length of the incident atoms, In and Se adatoms can reach and incorporate at step edges before nucleating new islands on the terraces. This promotes ordered step-flow growth and results in the characteristic step-like surface morphology.

On the nominally on-axis substrate, the surface pyramids exhibit two possible in-plane orientations related by a 180º rotation (Figure 1c, bottom panel), suggesting the presence of two orientational domains. In contrast, growth on the miscut substrate breaks the equivalence between these two configurations, thereby promoting a higher degree of orientational order. Notably, the root-mean-square (rms) roughness of the surface is substantially smaller in the case of the InSe layers grown on the miscut substrate and amounts to 0.8 nm, while it is equal to 3.5 nm in the case of InSe growth on the on-axis substrate.

The substrate miscut affects not only the surface morphology but also the overall growth process. For the InSe layer grown on the nominally on-axis substrate, indium droplets are observed on the surface (Figure 1d). These droplets have diameters of several micrometers and are absent at the surface of the layer grown on the miscut substrate. Indium droplets typically form when excess indium atoms are not incorporated into the InSe crystal. Furthermore, the growth rate of epitaxial InSe layers on the miscut substrate is approximately 3.3 times higher than that on the nominally on-axis substrate (Figure 1e). After 5 h of growth, the layer thicknesses are approximately 200 nm and 60 nm for growth on the miscut and nominally on-axis substrates, respectively (Figure 1e). These results suggest that the optimal growth conditions depend on the presence of a substrate miscut.

This difference may be related to the presence of parallel, aligned step edges along the [0-11] direction, which may serve as preferential sites for InSe nucleation on the miscut substrate. In contrast, nucleation sites on the nominally on-axis substrate are more randomly distributed and may be less numerous. Consequently, incorporation at step edges may make a substantial contribution to the overall growth of the epitaxial InSe layer.

To directly examine the crystalline structure of the InSe layers and determine the relative orientation of the InSe lattice and the GaAs (111)B substrate at the interface, high-resolution scanning transmission electron microscopy (STEM) is performed (Figure 2). The images reveal a relatively sharp interface between the zinc-blende GaAs substrate and the layered InSe crystal lattice characterized by well-defined van der Waals planes. These planes are not parallel to the InSe/GaAs interface but are tilted by approximately 5º, consistent with the substrate miscut (Figure 2a). Furthermore, the individual van der Waals planes meet the substrate at different positions along the interface. The approximate positions at which the individual planes meet the interface, which are difficult to determine precisely because of local lattice disorder, are indicated by yellow arrows in Figure 2. This observation is consistent with the InSe lattice being tilted relative to the substrate surface by an angle corresponding to the substrate miscut, supporting the proposed model of the epitaxial growth of 2D InSe on miscut GaAs substrates (Figure 1b).

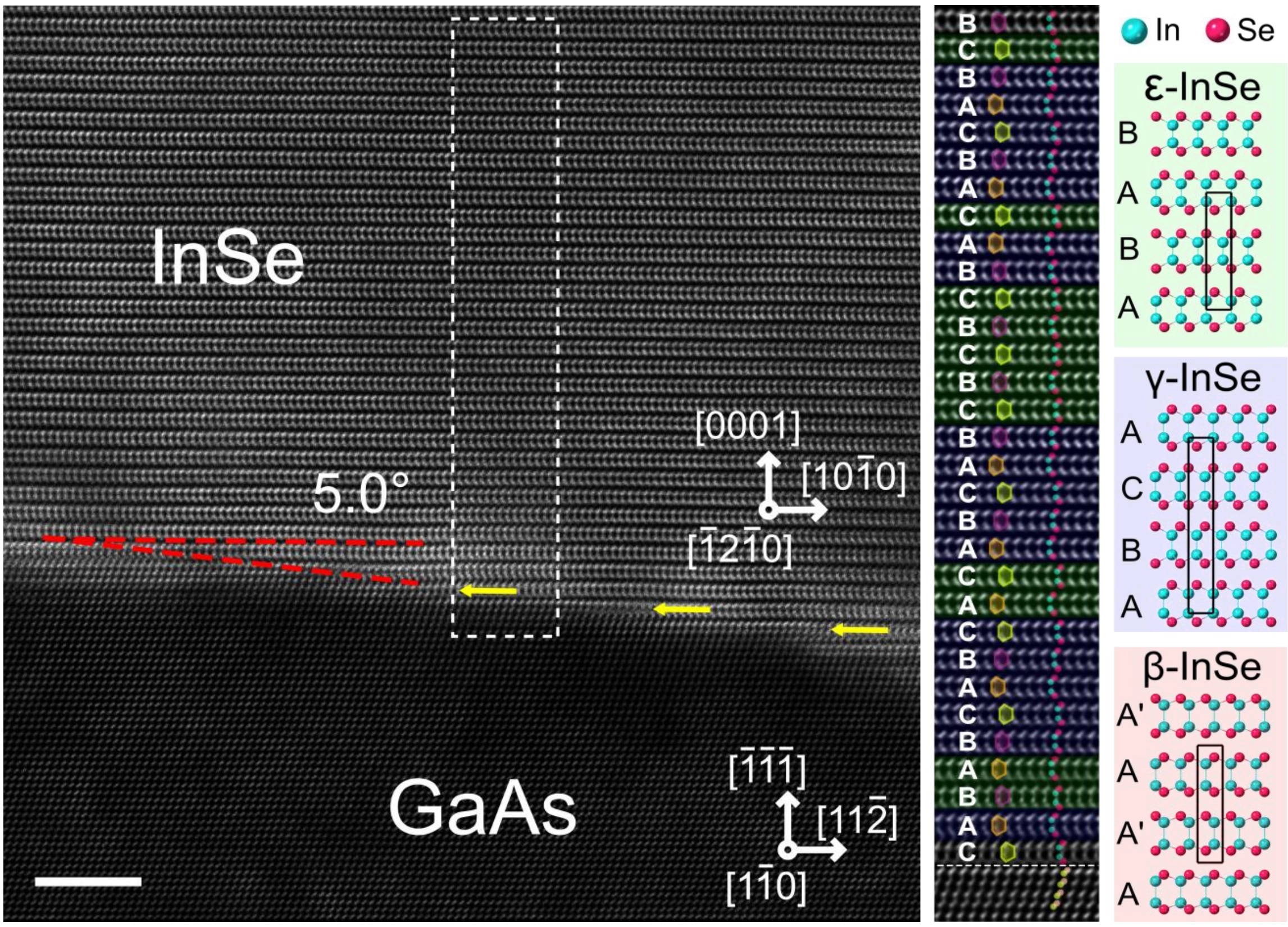

**Figure 2** Cross-sectional scanning transmission electron microscopy (STEM) image of a 2D InSe layer grown on a GaAs (111)B substrate with a 5º miscut, showing a relatively sharp interface between the two materials. The van der Waals planes of 2D InSe are inclined relative to the interface at an angle approximately corresponding to the substrate miscut, as indicated by the red dashed lines; yellow arrows indicate the approximate points at which individual van der Waals planes meet the GaAs (111)B substrate. The scale bar amounts to 5 nm; identification of γ-InSe (violet) and ε-InSe (geen) polytypes in InSe thin films is demonstrated on the close-up, right panel.

The relative alignment of adjacent Se–In–In–Se van der Waals quadruple layers determines the InSe polytype, with β-InSe, γ-InSe, and ε-InSe representing distinct stacking arrangements. These polytypes differ in the relative translational and/or rotational relationships between the crystal lattices of adjacent layers [33,34]. Notably, γ-InSe is found to be the predominant polytype in 2D InSe layers grown on the miscut substrate, Figure 2. In this polytype, adjacent layers are translated in-plane by one-third of a primitive lattice vector, resulting in an ABC-type stacking sequence. In addition to γ-InSe, inclusions of ε-InSe, characterized by an AB-type stacking sequence, are also observed, Figure 2. Importantly, no polytypes involving rotational changes in the relative orientation of adjacent layers, such as β-InSe, are observed. In contrast, InSe films grown on nominally on-axis GaAs (111)B substrates exhibit a greater diversity of polytypes and polymorphs, including a substantial fraction of the β-InSe polytype [27].

The structural quality of the 2D InSe films is further assessed by Raman spectroscopy and X-ray diffraction (XRD), as shown in Figure 3. The Raman spectra of the layers grown on substrates with and without miscut exhibit three characteristic modes: at 116, 179, and 228 $cm^{-1}$ (Figure 3a). These modes have previously been assigned to two out-of-plane $A_1$ modes and one in-plane $E_g$ mode, and are characteristic of γ-InSe [21,35]. However, these modes are also observed in the Raman spectra of other InSe polytypes, including β-InSe and ε-InSe, which share the same atomic arrangement within an individual Se–In–In–Se quadruple layer [27,35–37]. The full width at half maximum (FWHM) of the $A_1$ mode at 116 $cm^{-1}$ is 4.4 $cm^{-1}$ for the layer grown on the miscut substrate and 4.7 $cm^{-1}$ for the layer grown on the nominally on-axis substrate. These relatively narrow linewidths are consistent with a high degree of crystalline quality in the InSe films grown on both substrates. The lower Raman signal intensity measured for the layer grown on the on-axis substrate is attributed to its smaller thickness.

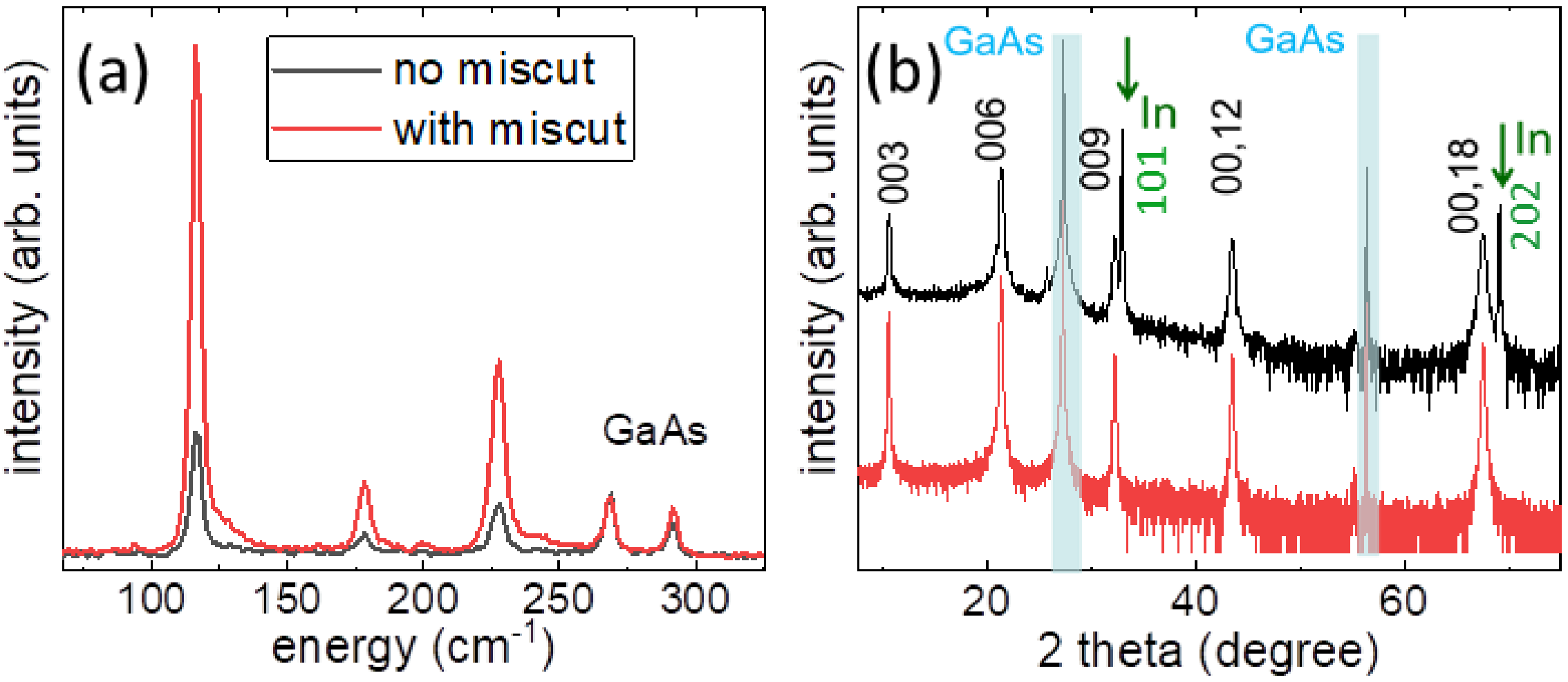

**Figure 3** Structural quality of γ-InSe thin films grown on GaAs (111)B substrates with and without a miscut, assessed by (a) Raman spectroscopy, using 532 nm laser excitation at room temperature, and (b) X-ray diffraction (XRD) using $2\theta$-$\omega$ scans. Diffraction peaks originating from the GaAs substrate are shaded in gray, while those corresponding to crystalline indium are marked with green arrows. The narrow Raman linewidths and XRD peaks are consistent with a high degree of crystalline order in the layers grown on both substrates.

The X-ray diffraction (XRD) patterns of InSe thin films grown on both substrates exhibit diffraction peaks at $2\theta$ values of 10.5º, 21.2º, 32.2º, 43.3º, and 67.6º (Figure 3b). These peak positions are in good agreement with the (003), (006), (009), (00 12), and (00 18) reflections of γ-InSe, respectively [38]. However, it should be emphasized that $2\theta$–$\omega$ scans alone cannot distinguish between γ-InSe, β-InSe, and ε-InSe because the spacings between the adjacent van der Waals planes are very similar in these polytypes. The diffraction peaks from both samples are relatively narrow, consistent with a high degree of crystalline order irrespective of the presence or absence of substrate miscut. For the layer grown on the on-axis substrate, additional diffraction peaks corresponding to crystalline indium are observed and marked in green in Figure 3b. This finding is consistent with the presence of indium droplets on the surface of this sample (Figure 1d).

Low-temperature photoluminescence (PL) spectra of InSe thin films grown simultaneously on substrates with and without a miscut are shown in Figure 4a. For the layer grown on the miscut substrate, the PL spectrum exhibits two emission peaks at 1.27 and 1.20 eV, with an overall emission intensity substantially higher than that of the layer grown on the nominally on-axis substrate. Notably, the higher-energy peak at 1.27 eV is absent from the spectrum of the layer grown on the nominally on-axis substrate. Two additional weak emission peaks above 1.3 eV (Figure 4a) are attributed to deep-level defects in the GaAs substrate, as similar features are also observed in the PL spectrum of a bare GaAs substrate (not shown). Based on its emission energy, the 1.27 eV peak is tentatively assigned to near-band-edge emission from the 2D InSe layer, whereas the lower-energy peak at 1.20 eV is attributed to defect-related emission. These assignments are further supported by the evolution of the PL spectra with excitation fluence and temperature (Figures 4b,c).

As discussed above, the InSe layer grown on the nominally on-axis substrate is approximately 3.3 times thinner than that grown on the substrate with a 5º miscut (Figure 1e). To compare the optical properties of films with similar thicknesses, an additional reference sample consisting of a 200 nm-thick InSe film was grown on a nominally on-axis GaAs (111)B substrate. During MBE growth, the In/Se flux ratio was slightly reduced from 0.60 to 0.55 to suppress the formation of indium droplets on the surface.

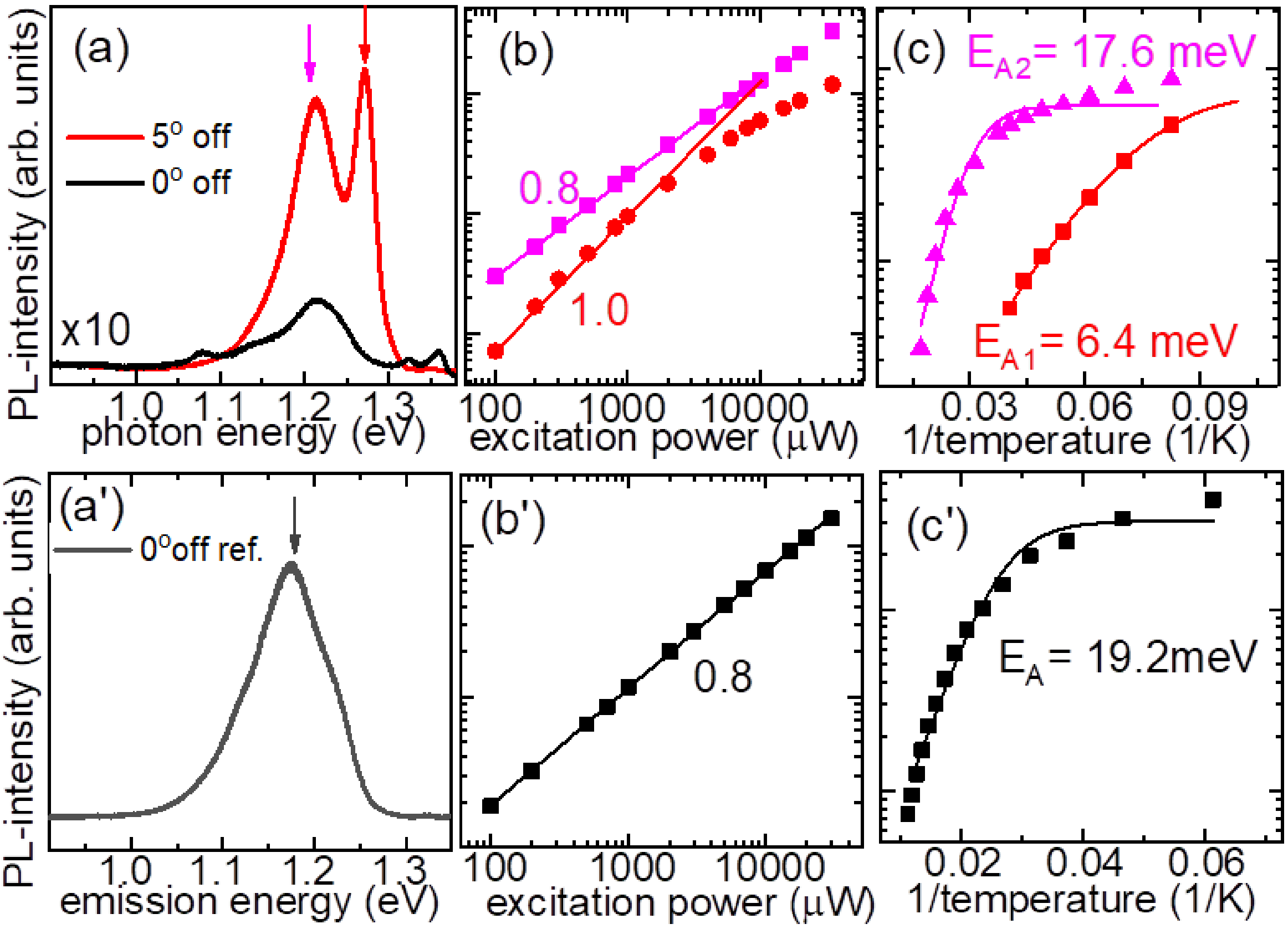

**Figure 4** Photoluminescence (PL) from InSe thin films on (111)B GaAs substrate (a) PL-spectrum from two samples grown simultaneously on both substrates: with and without miscut (a’) PL-spectrum of the reference sample with 200 nm thick InSe film grown on a substrate without the miscut. The measurements are performed at 10 K with the excitation laser line of 405 nm, and the excitation power of 30 mW; (b) increase of the PL-intensity with increasing excitation power at 10 K for the high energy line at 1.27 eV (magenta) and low energy line at 1.20 eV (red) for InSe films grown on the substrate with miscut (b’) without the miscut (reference sample); the solid lines represent fits to this dependence with powe r functions with exponents fitted for every PL-line (c) Arrhenius plot of the PL-intensity dependence on temperature performed with the excitation power of 0.5 mW for both lines from the layer grown with miscut (c’) without the miscut (reference sample); solid lines represents the fit described in the text, $E_A$ denotes the thermal activation energy of non-radiative processes determined for every optical transition

The PL spectrum of this reference sample exhibits a single distinct emission band, with a maximum at approximately 1.9 eV, which is attributed to defect-related emission (Figure 4a′). Importantly, no distinct near-band-edge emission is observed. This result supports the interpretation that the absence of near-band-edge emission in films grown on nominally on-axis substrates is associated with the absence of a substrate miscut rather than simply with reduced film thickness. However, the total PL intensity of the reference sample is substantially higher than that of the thinner film grown on the nominally on-axis substrate and is comparable to that of the InSe film grown on the miscut substrate.

To further investigate the origin of the observed emission bands and distinguish near-band-edge from defect-related emission, the dependence of PL spectra on excitation power was measured for approximately 200 nm-thick InSe films grown on substrates with and without a miscut (Figures 4b and 4b′, respectively). For the film grown on the miscut substrate, the integrated PL intensity of the higher-energy peak at 1.27 eV increases almost linearly with increasing excitation power. The data are fitted using a power-law function where the exponent is a fitting parameter. The resulting exponent is equal to 1.0, which is consistent with near-band-edge emission. However, at excitation powers above 2 mW, the PL intensity exhibits a tendency toward saturation. This behavior suggests that the emission may originate from radiative recombination involving shallow defect states rather than exclusively from free-exciton recombination. In contrast, the integrated intensity of the low-energy peak at 1.20 eV increases sublinearly with excitation power, yielding an exponent of 0.8. This sublinear dependence is consistent with defect-related emission involving localized states. Similarly, the broad emission band observed for the film grown on the nominally on-axis substrate exhibits an exponent of 0.8 (Figure 4b′), suggesting that it may have a similar origin to the low-energy emission band observed for the film grown on the miscut substrate.

Similar conclusions can be drawn from the temperature dependence of the PL intensity (Figures 4c and 4c′). The integrated intensity of each emission band was plotted as a function of inverse temperature in an Arrhenius representation, and the data were fitted using a thermal-quenching model of the form $I(T)= I0 / (1+\exp(-E_A/k_bT)$. Here, $I(T)$ is the integrated PL intensity at temperature $T$, $I0$ is the low-temperature limiting intensity, $E_A$ is the activation energy associated with thermal quenching, $k_b$ is the Boltzmann constant, and $C$ is a fitting parameter describing the relative contribution of thermally activated non-radiative recombination. The high-energy emission band quenches rapidly with increasing temperature and is no longer discernible at approximately 40 K. The corresponding activation energy, $E_{A1} = 6.4$ meV, is comparable to the exciton binding energy reported for bulk InSe. In contrast, the low-energy emission band persists to higher temperatures and exhibits a substantially larger activation energy of 17.6 meV. A similar value of 19.2 meV is obtained for the reference film grown on the nominally on-axis substrate (Figure 4c′). The comparable activation energies support the interpretation that the broad emission from the reference film and the low-energy band from the film grown on the miscut substrate have a similar, likely defect-related origin. Taken together, the excitation-power and temperature-dependent PL measurements support our central conclusion that the improved structural order of InSe films grown on miscut GaAs (111)B substrates is associated with the emergence of a distinct near-band-edge emission feature.

## Discussion

The observation of near-band-edge (NBE) emission is consistent with the improved structural order of InSe films grown on miscut substrates. In contrast, the X-ray diffraction (XRD) and Raman spectroscopy results suggest broadly similar structural quality for 2D InSe films grown with and without a substrate miscut. This apparent discrepancy may be explained, at least in part, by the polytypism of InSe. As discussed above, neither conventional $2\theta$–$\omega$ XRD scans nor Raman spectroscopy readily distinguish between different InSe polytypes or identify mixtures of polytypes within the films. The observed Raman modes primarily arise from vibrations within individual Se–In–In–Se van der Waals quadruple layers, whereas the positions of the diffraction peaks in $2\theta$–$\omega$ scans are largely determined by the interlayer spacing, which is similar for the different InSe polytypes.

By contrast, differences in the electronic band structures and band-gap energies of the InSe polytypes may give rise to differences in their optical emission spectra. Furthermore, the coexistence of different polytypes and rotational disorder within an InSe film may introduce structural defects, including twin boundaries that can adversely affect its optical properties. Such effects may account for the weaker or absent NBE emission observed in films grown on nominally on-axis substrates, where a greater diversity of polytypes and orientational configurations has been observed.

In conclusion, we have demonstrated the molecular beam epitaxy (MBE) of 2D InSe layers on conventional GaAs (111)B substrates with and without a miscut toward the [2,-1,-1] direction. Growth on the miscut substrate results in a characteristic step-like surface morphology, consistent with step-flow growth. In this case, the InSe van der Waals planes are tilted relative to the substrate surface by an angle approximately equal to the substrate miscut, suggesting that growth proceeds predominantly at the step edges. In contrast, γ-InSe layers grown on nominally on-axis substrates exhibit pyramidal surface features with triangular bases oriented along different in-plane directions, suggesting the presence of multiple orientational domains.

Transmission electron microscopy further reveals that the InSe layers grown on miscut substrates consist predominantly of γ-InSe, with inclusions of the ε-InSe polytype. These two polytypes differ in the relative in-plane translations of adjacent Se–In–In–Se quadruple layers, resulting in ABC- and AB-type stacking sequences for γ-InSe and ε-InSe, respectively. Notably, no polytypes involving rotational changes in the relative orientation of adjacent quadruple layers were identified. This increased structural and orientational order is accompanied by the emergence of a distinct near-band-edge (NBE) emission band at 1.27 eV in the PL spectrum of the InSe layers grown on miscut substrates.

Our findings establish substrate miscut as a promising parameter for controlling the structural and optical properties of epitaxial van der Waals semiconductors. This approach may facilitate the development of high-quality epitaxial quantum structures based on III–VI van der Waals semiconductors, including InTe/InSe heterostructures, In(Te,Se)/InSe multiple quantum wells, and superlattices. The substrate miscut introduces an additional degree of freedom for controlling the orientation of the van der Waals planes relative to the substrate surface, offering a potential route to improving the structural order and optical emission properties of epitaxial van der Waals semiconductor heterostructures.

## Experimental Methods

MBE details: the samples are grown in a system for molecular beam epitaxy by PREVAC equipped with separate In and Se Knudsen effusion cells. In and Se atomic fluxes are characterized by the beam equivalent pressures of $4.4 \cdot 10^{-8}$ and $7.2 \cdot 10^{-8}$ mbar, respectively. GaAs substrates are thermally deoxidized at $590^{o}C$ prior to the growth of the InSe films at $450^{o}C$. The growth is monitored *in situ* using RHEED (Staib) for which the electron acceleration voltage is set to 15 kV and the electron current - to 1.5 A.

For the sample characterization scanning electron microscope Zeiss Auriga miscroscope is used with the electron acceleration voltage set to 6 kV and the probe current to 500 pA. The crystalline structure of InSe-films is investigated using a monochromated FEI Titan Cube 80–300 TEM operated at 300 kV. High-resolution imaging was performed in scanning TEM (STEM) mode with a high-angle annular dark-field (HAADF) detector. The sample for TEM measurements was prepared as a thin cross-section using the focused ion beam (FIB) technique.

For low temperature photoluminescence (PL), samples are placed in a closed cycle cryostat, by Oxfors Instruments, at 10 K. 405 nm laser excitation line is focused down to 0.1 mm diameter spot. To detect the signal 303 mm monochromator, SR 303i by Andor, equipped with InGaAs detector array, iDus InGaAs 1.7, is used. Room temperature Raman scattering measurements are performed using a Renishaw inVia Raman Microscope with a 532 nm line. The laser beam is focused on the sample by an x100 objective in the backscattering geometry and the average excitation power is set to 3 mW.

**Acknowledgements**

This work has been partially supported by the National Centre of Science (Poland) through grant 2025/59/B/ST11/01713, and by the Foundation for Polish Science project “MagTop” no. FENG.02.01-IP.05-0028/23 co-financed by the European Union from the funds of Priority 2 of the European Funds for a Smart Economy Program 2021–2027 (FENG). The authors acknowledge also the financial support provided by the Polish Ministry of Science and Higher Education through SPUB subsidies for financing the maintenance of the Molecular Beam Epitaxy (MBE) Laboratory of Semiconductor Nanostructures (31/623767/SPUB/SP/2025) and the Electron Microscopy and Nanolithography Laboratory (21/599012/SPUB/SP/2024). PW and VB acklowledge the Joint Polish-Ukrainian Project for years 2025-2027 under the agreement between the Polish Academy of Sciences and the National Academy of Sciences of Ukraine entietled “Novel van der Waals structures for optoelectronics and quantum technologies”.

**Data availability statement**

The data that support the findings of this study are available from the corresponding author upon reasonable request.

**Conflict of interest**

There are no conflicts of interest to declare.